\documentclass[letterpaper,twocolumn,10pt]{article}
\usepackage{usenix2019_v3}

\usepackage{tikz}
\usepackage{amsmath}
\usepackage{amssymb}
\usepackage[ruled,vlined]{algorithm2e}
\usepackage{array}
\usepackage{tcolorbox}
\newtcolorbox{insightbox}{colback=black!5, colframe=black!45, boxrule=0.5pt,
  arc=0pt, left=4pt, right=4pt, top=3pt, bottom=3pt}

\usepackage{filecontents}

\usepackage{xspace}
\newcommand{\ours}{\texttt{QuadDrift}\xspace}
\newcommand{\polEFT}{\texttt{Earliest-Finish-Time}\xspace}
\newcommand{\polTS}{\texttt{Threshold-Switch}\xspace}
\newcommand{\polWS}{\texttt{Weighted-Score}\xspace}

\begin{document}

\date{}

\title{\Large \bf Minimizing Queueing Externality for Prefill Routing in Disaggregated LLM Serving}

\author{
{\rm Zhenzheng Li}$^{*}$\\
JD.com, Inc.
\and
{\rm Lianchen Jia}$^{*}$$^{\dagger}$\\
JD.com, Inc.
\and
{\rm Shaoyuan Huang}\\
JD.com, Inc.
\and
{\rm Jiazuo Yu}\\
Dalian University of Technology
\and
{\rm Lian Liu}\\
JD.com, Inc.
\and
{\rm Yudian Zhang}\\
Peking University
\and
{\rm Peng Du}\\
JD.com, Inc.
\and
{\rm Wen Hu}$^{\dagger}$\\
JD.com, Inc.
} 

\maketitle

{\let\thefootnote\relax
\footnotetext{%
$^{*}$Equal contribution. $^{\dagger}$Corresponding author.\\
Emails: \texttt{zhenzhengli@mail.bnu.edu.cn, \{jialianchen.1,huwen.31\}@jd.com}%
}}

\begin{abstract}

In disaggregated LLM serving, prefill routing selects a prefill instance per request, trading cache affinity against load balance to minimize total Time To First Token~(TTFT).
Existing policies incur high TTFT, primarily from long queueing time.
This queueing time arises because every request acts as both a victim and a culprit of queueing delay.
Once routed, a request waits behind the backlog left by earlier decisions, while its uncached tokens enlarge that backlog and delay later requests, creating a queueing externality.
These policies, however, treat each request only as a victim, ignoring this externality.

We present \ours, a parameter-free prefill routing policy that treats each request as a culprit to minimize its modeled queueing externality.
Specifically, \ours selects the instance where the sum of squared backlogs increases the least, without predicting future arrivals.
We prove that \ours is throughput-optimal under a given cache state.
Compared with baselines at their best per-workload settings, \ours reduces P90 TTFT by up to 92.6\% on GPU testbeds and serves $1.23\times$ higher load or meets a $2.9\times$ tighter SLO.
In production across hundreds of GPUs, \ours reduces P50, P90, and P99 TTFT by 28\%, 49\%, and 42\% relative to the previous router.

\end{abstract}

\section{Introduction}
\label{sec:intro}

Large Language Model~(LLM) serving increasingly adopts Prefill-Decode~(PD) disaggregation, which runs prefill and decode on separate instances~\cite{zhong2024distserve, patel2024splitwise, zhao2025insights}.
For each arriving request, prefill routing selects a prefill instance.
Each prefill instance maintains its own prefix cache~\cite{yu2025stateful, zheng2024sglang}, so the selected instance skips the cached prefix of the request and computes only its remaining uncached tokens~\cite{gao2024cachedattention}, the number of which depends on the routing choice.
Before executing, the request queues behind the \emph{backlog} of the selected instance, namely the total uncached tokens of unfinished prefill requests on that instance.
Keeping the request on its cache-affine instance, which holds its longest cached prefix, minimizes execution time.
Diverting it to a less-loaded instance reduces queueing time but at the cost of computing extra uncached tokens~\cite{pai1998locality, mirrokni2018consistent}.
Deciding whether to divert requires a \emph{weight of extra prefill}: how large a backlog gap justifies computing one extra uncached token.
With this weight, the router trades cache affinity against load balance to minimize the total Time To First Token~(TTFT) of all requests~\cite{yuan2026dualmap}.

\begin{figure}[t]
\centering
\includegraphics[width=\columnwidth]{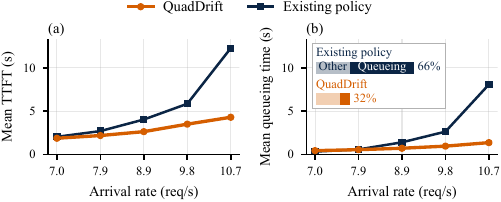}
\caption{\label{fig:teaser} (a) Mean TTFT and (b) mean queueing time of \ours and an existing policy~\cite{nvidia2025dynamo} on a production trace over 32~GPUs~(\S\ref{sec:eval-scale}). Ignoring queueing externality, the existing policy incurs long queueing time that accounts for 66\% of TTFT at 10.7~req/s. By minimizing queueing externality, \ours reduces both queueing time (32\% of TTFT) and TTFT.}
\end{figure}

Existing prefill routing policies~(\S\ref{sec:setup}) either combine cache hit ratio and request count via tunable parameters~\cite{sglgateway, llmd2025}, or minimize the prefill completion time of the request being routed~\cite{nvidia2025dynamo, zhang2026simple, qin2025mooncake}.
Despite their different designs, both approaches set the weight of extra prefill in advance and keep it static throughout the run.
Yet as the workload varies, these policies incur high TTFT even at their best parameter setting~(\S\ref{sec:obs1}).
This degradation arises primarily from queueing time rather than execution time: in Figure~\ref{fig:teaser}, queueing time accounts for 66\% of mean TTFT at 10.7~req/s under an existing policy.

This long queueing time stems from a dual role: every request acts as both a victim and a culprit of queueing delay.
Once routed to an instance, a request is a victim of queueing delay from the backlog left by earlier routing decisions~\cite{Harchol-Balter_2013}.
In turn, that same request becomes a culprit: adding its uncached tokens to that backlog imposes queueing delay on later requests.
This imposed delay is the \emph{queueing externality} of the routing decision~\cite{haviv1998externalities, hyytia2012size, jacobovic2024externalities}~(\S\ref{sec:externality}).
Across all requests, every queueing delay suffered by a victim is imposed by earlier culprits.
Total queueing time therefore accumulates from the queueing externality of every routing decision.
Existing policies, however, treat the request being routed only as a victim and ignore its queueing externality~(\S\ref{sec:backlog}).

This omission matters: although one token of backlog and one uncached token contribute equally to the prefill completion time of a request, they affect its queueing externality asymmetrically.
At the decision level, a policy that ignores this asymmetry can route a request to save a few seconds on its prefill completion time while imposing tens of seconds of queueing delay on later requests.
At the pool level, the asymmetry makes the appropriate weight of extra prefill vary with both backlogs and uncached tokens.
Even when parameters are tuned in advance, any static weight deviates in one of two directions as the workload shifts continuously~\cite{xiang2026servegen, wang2025burstgpt}.
In one direction, keeping requests on congested cache-affine hotspots causes a local backlog to accumulate.
In the other, over-diverting requests to less-loaded instances forces extra prefill and causes a global backlog to accumulate.
Both forms of backlog in turn impose long queueing delays on later requests, degrading TTFT.

We present \ours, a prefill routing policy that minimizes the modeled queueing externality of each routing decision~(\S\ref{sec:backlog-cost}).
Under our queueing model, this externality is proportional to the increase in the sum of squared backlogs, so \ours routes each request to the instance where adding its uncached tokens increases this sum the least~(\S\ref{sec:rule}).
\ours adapts the weight of extra prefill to current backlogs and uncached tokens, requiring neither future arrival prediction nor a tunable parameter~(\S\ref{sec:implies}).
When a less-loaded instance has a small backlog, \ours becomes more willing to divert a request away from a cache-affine hotspot to avoid a local backlog.
Conversely, when backlogs are large across instances, \ours diverts more selectively and tends to keep a request on its cache-affine instance to avoid a global backlog.
Furthermore, we prove that \ours is throughput-optimal under a given cache state~(Appendix~\ref{app:proof} in the supplementary material).

We implement \ours in the PD router of sgl-model-gateway~\cite{sglgateway}~(\S\ref{sec:impl}).
We evaluate \ours on 16- and 32-GPU testbeds by replaying production traces~(\S\ref{sec:eval-ttft}--\S\ref{sec:eval-mech}).
Compared with baselines~\cite{sglgateway, llmd2025, nvidia2025dynamo} at their best parameter setting for each workload, \ours reduces P90 TTFT by up to 92.6\% and serves $1.23\times$ higher load or meets a $2.9\times$ tighter SLO.
We also deploy \ours in a production cluster with hundreds of GPUs~(\S\ref{sec:eval-prod}).
Compared with the previous router, \ours reduces P50, P90, and P99 TTFT by 28\%, 49\%, and 42\%.
Our contributions are as follows:
\begin{itemize}
  \item We attribute the TTFT degradation of existing prefill routing policies across workloads to ignoring queueing externality~(\S\ref{sec:motivation}).

  \item We present \ours, a parameter-free policy that minimizes modeled queueing externality, and prove it is throughput-optimal under a given cache state~(\S\ref{sec:design}).

  \item We implement \ours and evaluate it on GPU testbeds and a production cluster with hundreds of GPUs~(\S\ref{sec:impl}--\S\ref{sec:eval}).
\end{itemize}

\section{Motivation}
\label{sec:motivation}

\subsection{Prefill Instance Routing}
\label{sec:setup}

In PD-disaggregated serving~\cite{zhong2024distserve, patel2024splitwise, qin2025mooncake}, the router selects a prefill instance and a decode instance independently for each arriving request $r$.
This paper studies prefill instance routing to minimize the total TTFT of all requests.
For request $r$ with prompt length $L_r$, $H_{r,p}$ denotes the cached prefix length on instance $p$, and $m_{r,p} = L_r - H_{r,p}$ denotes the uncached tokens that instance $p$ would compute if selected.
Before executing on instance $p$, request $r$ queues behind $W_p$, the current backlog of uncached tokens from unfinished prefill requests on $p$.
Routing $r$ thus trades execution time against queueing time~\cite{yuan2026dualmap}: keeping $r$ on its cache-affine instance $p$ minimizes execution time, whereas diverting $r$ to a less-loaded instance $p'$ ($W_{p'} < W_p$) reduces queueing time at the expense of computing $m_{r,p'} - m_{r,p}$ extra uncached tokens.

\paragraph{Existing policies.} Algorithm~\ref{alg:existing} summarizes the representative prefill routing policies:
\begin{itemize}
  \item \textbf{\polWS}~\cite{llmd2025} computes a normalized hit ratio score from $H_{r,p}$ and a load score from the number of waiting requests $q_p$ and the queue capacity $q_{\max}$ on each instance.
  It selects the instance that maximizes the sum of the two scores, with the hit ratio score weighted by a tunable parameter $w$.
  
  \item \textbf{\polTS}~\cite{sglgateway, zheng2024sglang} routes $r$ to the cache-affine instance when the numbers of outstanding requests $o_p$ are balanced across instances and the hit ratio there exceeds a tunable threshold $\theta$.
  Otherwise, it routes $r$ to the instance with the fewest outstanding requests.
  
  \item \textbf{\polEFT}~\cite{nvidia2025dynamo, zhang2026simple, qin2025mooncake} routes $r$ to the instance that minimizes $W_p + m_{r,p}$.
  At prefill service rate $\mu$, this token sum is proportional to the prefill completion time $\tau_p = (W_p + m_{r,p})/\mu$ of request $r$.
\end{itemize}

Despite their different designs, these policies share a common mechanism: they fix the weight of extra prefill, which determines how large a backlog gap between the cache-affine and less-loaded instances justifies computing one extra uncached token on the less-loaded instance.
\polTS and \polWS combine cache hit ratio and request count through tunable parameters $\theta$ and $w$.
These parameters are set in advance, and each setting implicitly fixes the weight of extra prefill throughout the run.
By contrast, \polEFT fixes this weight explicitly at $1$, diverting a request whenever the backlog gap exceeds the extra uncached tokens.
We next replay production traces on a GPU testbed to examine how these policies perform across workloads.

\begin{algorithm}[t]
  \caption{Existing policies}
  \label{alg:existing}
  \small
  \DontPrintSemicolon
  \LinesNumbered
  \SetKwProg{Proc}{procedure}{}{}
  \BlankLine
  \Proc{\textsc{\polWS}($H_{r,p}, q_p; \{w\}$)}{
    \tcp{Normalized hit ratio.}
    $\mathit{hit}_p \gets (H_{r,p} - \min_p H_{r,p})/(\max_p H_{r,p} - \min_p H_{r,p})$\;
    \tcp{Fewer waiting requests, higher score.}
    $\mathit{load}_p \gets 0.5\cdot(1 - \min(q_p, q_{\max})/q_{\max})$\;
    \Return{$\arg\max_p\ w\cdot \mathit{hit}_p + \mathit{load}_p$}\;
  }
  \BlankLine
  \Proc{\textsc{\polTS}($L_r, H_{r,p}, o_p; \{\theta\}$)}{
    \tcp{Uneven request counts: ignore the cache.}
    \If{$\max o_p > \min o_p + 64$ \textbf{and} $\max o_p > 1.5\cdot\min o_p$}{
      \Return{$\arg\min_p o_p$}\;
    }
    \tcp{Large hit ratio: use the cache.}
    $p^* \gets \arg\max_p H_{r,p}$\;
    \lIf{$H_{r,p^*}/L_r > \theta$}{\Return{$p^*$}}
    \tcp{Fallback.}
    \Return{$\arg\min_p o_p$}\;
  }
  \BlankLine
  \Proc{\textsc{\polEFT}($W_p, m_{r,p}$)}{
    \tcp{Prefill completion time; $\mu$ drops out.}
    \Return{$\arg\min_p W_p + m_{r,p}$}\;
  }
\end{algorithm}

\begin{figure}[t]
\centering
\includegraphics[width=\columnwidth]{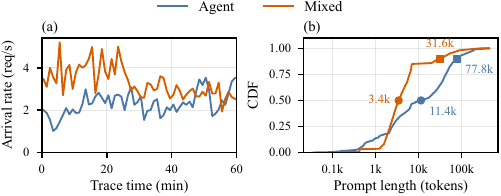}
\caption{\label{fig:workload} Characteristics of Agent and Mixed at their recorded arrival rate (replay speed 1$\times$): (a) arrival rate (req/s) and (b) prompt-length CDF with P50 and P90 marked.}
\end{figure}

\paragraph{Testbed and trace replay.}
We measure the existing policies on a 16-GPU testbed serving DeepSeek-V4-Flash~\cite{deepseekai2026deepseekv4} with six prefill instances and two decode instances.
We use two traces from our production gateway, \textbf{Agent} and \textbf{Mixed}~(Figure~\ref{fig:workload}).
A replay speed of $x$ divides recorded arrival times by $x$ while preserving request order.
We test replay speeds of 2.5, 3, and 3.5$\times$ on Agent and 2, 3, and 4$\times$ on Mixed.
We cap output length at 64~tokens to keep the decode phase short and exclude the first 10\% of requests in each run as warm-up.
Each prefill instance has a measured service rate of $\mu \approx 13.6$k uncached tokens per second.
Pool utilization $\rho$ is the arrival rate of uncached tokens divided by the total service rate of the prefill instances.
When $\rho > 1$, uncached tokens arrive faster than the prefill instances can serve them.

\begin{table}[t]
\centering
\footnotesize
\setlength{\tabcolsep}{2.5pt}
\caption{\label{tab:loss} Mean / P90 TTFT~(s) on Agent and Mixed across arrival rates. Each policy uses its best parameter setting~(by P90 TTFT) in each workload.}
\begin{tabular*}{\dimexpr0.93\columnwidth+16pt\relax}{@{\hspace{4pt}}l@{\extracolsep{\fill}}ccc@{\hspace{4pt}}}
\hline
\multicolumn{4}{c}{Agent} \\
Policy / arrival rate & 5.75 req/s & 6.9 req/s & 8.05 req/s \\
\hline
\polEFT{} & \textbf{3.68} / 8.85 & 9.17 / 20.74 & 33.56 / 62.78 \\
\polTS{} & 9.12 / 29.13 & 13.22 / 36.87 & 22.52 / 55.11 \\
 & $(\theta=0.3)$ & $(\theta=0.5)$ & $(\theta=0.5)$ \\
\polWS{} & 3.83 / \textbf{8.71} & \textbf{4.93} / \textbf{12.75} & \textbf{8.19} / \textbf{17.61} \\
 & $(w=0.1)$ & $(w=0.1)$ & $(w=0.5)$ \\
\hline
\multicolumn{4}{c}{Mixed} \\
Policy / arrival rate & 6.66 req/s & 9.99 req/s & 13.31 req/s \\
\hline
\polEFT{} & \textbf{0.81} / \textbf{1.48} & \textbf{1.31} / \textbf{2.72} & \textbf{2} / \textbf{4.1} \\
\polTS{} & 2.63 / 8.08 & 5.3 / 16.14 & 6.41 / 18.59 \\
 & $(\theta=0.5)$ & $(\theta=0.5)$ & $(\theta=0.5)$ \\
\polWS{} & 1.34 / 2.91 & 2.03 / 4.31 & 2.93 / 6.22 \\
 & $(w=0.03)$ & $(w=0.03)$ & $(w=0.1)$ \\
\hline
\end{tabular*}

\end{table}

\subsection{TTFT Degradation of Existing Policies}
\label{sec:obs1}

\paragraph{Existing policies incur high TTFT as the workload varies.}
Table~\ref{tab:loss} reports the mean and P90 TTFT of each policy across arrival rates on both traces.
For each workload, each policy uses its best parameter setting by P90 TTFT, which rules out poor tuning.
Even at its best parameter setting, \polTS never achieves the lowest mean or P90 TTFT.
On Mixed, \polEFT achieves the lowest mean and P90 TTFT without tunable parameters, whereas \polWS incurs $1.5$--$2.0\times$ higher P90 TTFT.
On Agent at 8.05~req/s, however, \polEFT becomes the worst-performing policy, with a mean TTFT $4.1\times$ that of \polWS.
Moreover, the best parameter settings of \polWS~($w$ from $0.03$ to $0.5$) and \polTS~($\theta$ from $0.3$ to $0.5$) shift across workloads.
Neither the static weight of $1$ in \polEFT nor any single setting of $w$ or $\theta$ achieves the lowest TTFT across these workloads.

\begin{figure}[t]
\centering
\includegraphics[width=\columnwidth]{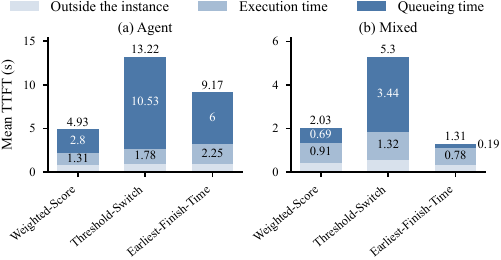}
\caption{\label{fig:split} Mean TTFT decomposed into queueing time, execution time, and time outside the instance on (a) Agent at 6.9~req/s and (b) Mixed at 9.99~req/s.}
\end{figure}

\paragraph{Queueing time drives the TTFT degradation across policies.}
To locate the source of these TTFT gaps, Figure~\ref{fig:split} decomposes mean TTFT into queueing time, execution time, and time outside the instance on Agent at 6.9~req/s and Mixed at 9.99~req/s.\footnote{Unless noted otherwise, the remaining analyses in \S\ref{sec:motivation} use these two arrival rates.}
Time outside the instance remains small across all three policies.
Mean execution time varies by $1.72\times$ on Agent and $1.69\times$ on Mixed.
By contrast, mean queueing time varies by $3.8\times$ on Agent and $18.1\times$ on Mixed.
Queueing time is therefore the primary source of the TTFT degradation across policies.

\subsection{The Queueing Externality of Routing}
\label{sec:determinants}
\label{sec:externality}

These gaps in queueing time arise because each routing decision imposes a queueing externality on later requests~\cite{haviv1998externalities, hyytia2012size, jacobovic2024externalities}.
When routed to instance $p$, request $r$ not only waits behind the existing backlog $W_p$ as a victim, but also acts as a culprit by adding its $m_{r,p}$ uncached tokens to $W_p$ and delaying later requests.
Total queueing time therefore accumulates from these imposed delays across all routing decisions.
We analyze queueing externality at two levels: the direct queueing delay at the decision level and the backlog accumulation at the pool level.

\begin{figure}[t]
\centering
\includegraphics[width=\columnwidth]{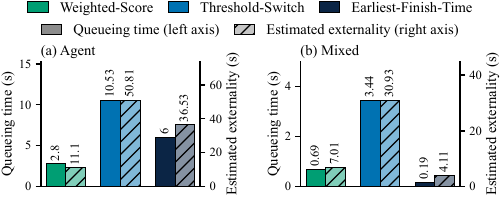}
\caption{\label{fig:motivation-externality} Per-request mean queueing time (left axis) and estimated queueing externality (right axis) on (a) Agent~(6.9~req/s) and (b) Mixed~(9.99~req/s). We upper-bound the externality of each request by $(N_r + N_r^\prime)$ multiplied by its execution time.}
\end{figure}

\paragraph{Decision-level queueing externality.}
Routing request $r$ to instance $p$ holds back later requests that arrive while $r$ queues~($N_r$ requests) and while $r$ executes~($N_r^\prime$ requests), delaying each by up to the execution time of $r$.
We therefore upper-bound the queueing externality of each request by $(N_r + N_r^\prime)$ multiplied by its execution time.
As Figure~\ref{fig:motivation-externality} shows, this upper bound exceeds mean queueing time because instances batch prefill requests concurrently.
Even so, mean queueing time aligns closely with this estimated externality in both ranking and relative magnitude across all three policies.
Accordingly, the policy with the smallest estimated externality achieves the lowest TTFT on both traces~(Figure~\ref{fig:split}).

\begin{figure}[t]
\centering
\includegraphics[width=\columnwidth]{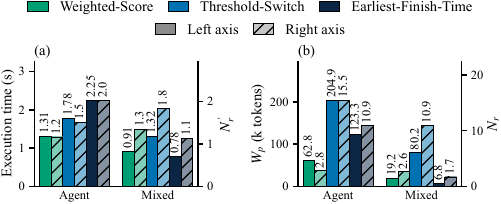}
\caption{\label{fig:overload} Per-request mean (a) execution time and number of later requests held back during execution~($N_r^\prime$), and (b) backlog at entry~($W_p$) and number of later requests held back during queueing~($N_r$) on Agent~(6.9~req/s) and Mixed~(9.99~req/s).}
\end{figure}

\begin{figure}[t]
\centering
\includegraphics[width=\columnwidth]{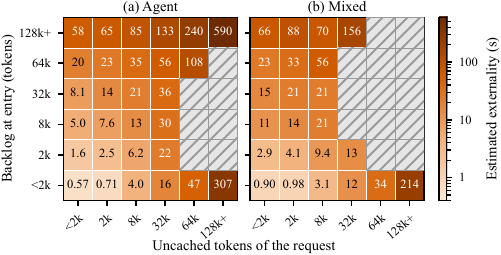}
\caption{\label{fig:amount-placement} Mean estimated queueing externality by uncached tokens and backlog at entry on (a) Agent~(6.9~req/s) and (b) Mixed~(9.99~req/s). Hatched cells contain fewer than 30 requests.}
\end{figure}

Figure~\ref{fig:overload} decomposes what drives this externality.
Waiting behind a larger backlog at entry $W_p$ increases $N_r$.
Computing more uncached tokens $m_{r,p}$ lengthens execution time, which increases both $N_r^\prime$ and the delay per held-back request.
Because $m_{r,p}$ enters both factors, $W_p$ and $m_{r,p}$ affect queueing externality asymmetrically.
Figure~\ref{fig:amount-placement} illustrates this asymmetry over estimated externalities that span two to three orders of magnitude~($0.57$--$590$~s on Agent and $0.90$--$214$~s on Mixed).
On Agent, a request with $<2$k uncached tokens entering a $64$k backlog averages 20~s of estimated externality.
In the reverse case, a request with $64$k uncached tokens entering a $<2$k backlog averages 47~s, $2.4\times$ higher.
On Mixed, the same reversal raises the estimated externality from 23~s to 34~s.
Ignoring queueing externality, \polEFT treats both cases identically because they share the same range of $W_p + m_{r,p}$.
As a result, \polEFT can divert a request from a cache-affine instance to a less-loaded instance to save a few seconds on its own prefill completion time, while imposing tens of seconds of additional queueing delay on later requests.

\begin{figure}[t]
\centering
\includegraphics[width=\columnwidth]{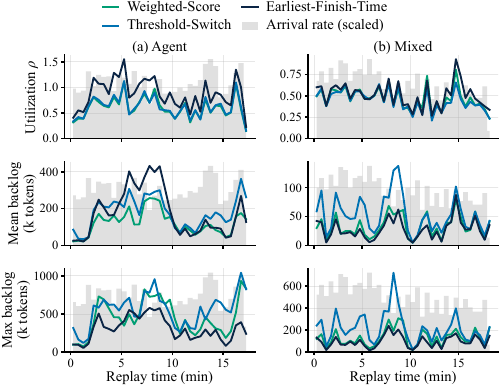}
\caption{\label{fig:motivation-timeseries} Utilization $\rho$, mean backlog, and maximum backlog across instances on (a) Agent~(6.9~req/s) and (b) Mixed~(9.99~req/s).}
\end{figure}

\paragraph{Pool-level backlog accumulation.}
Because $m_{r,p}$ and $W_p$ affect queueing externality asymmetrically~(Figure~\ref{fig:amount-placement}), the backlog gap that justifies computing one extra uncached token on a less-loaded instance shifts with both.
The weight of extra prefill should therefore adapt to both $m_{r,p}$ and $W_p$.
Existing policies instead keep this weight static~(\S\ref{sec:setup}).
As the workload varies, the appropriate weight moves accordingly, so any static weight, even one tuned in advance, deviates from it in one of two directions.
Over repeated routing decisions, these systematic deviations accumulate into either a local backlog or a global backlog across the pool~(Figure~\ref{fig:motivation-timeseries}).

\textbf{Local backlog.}
In one direction, keeping $w$ or $\theta$ static causes \polWS and \polTS to under-divert requests, leaving them on congested cache-affine hotspots even when other instances are lightly loaded.
Tracking request counts~($q_p$ or $o_p$) instead of $W_p$ compounds this under-diversion: because prompt lengths span orders of magnitude~(Figure~\ref{fig:workload}(b)), a few long prompts can mask a large backlog~\cite{xiang2026servegen}.
On Mixed, pool utilization $\rho$ remains below $1$, yet both policies accumulate a local backlog, with a higher maximum backlog across instances than \polEFT throughout the trace~(Figure~\ref{fig:motivation-timeseries}(b)).

\textbf{Global backlog.}
In the opposite direction, \polEFT over-diverts requests to less-loaded instances.
Although \polEFT tracks backlogs $W_p$ directly, fixing the weight of extra prefill at $1$ causes it to divert request $r$ from its cache-affine instance $p$ to a less-loaded instance $p'$ whenever $W_p - W_{p'} > m_{r,p'} - m_{r,p}$.
Even when backlogs are already large across all instances, this rule still diverts requests and forces $p'$ to compute extra uncached tokens.
On Agent, this extra prefill repeatedly pushes pool utilization $\rho$ above $1$~(Figure~\ref{fig:motivation-timeseries}(a)), accumulating a global backlog whose mean exceeds $200$k tokens per instance.

Either form of backlog increases the queueing delay imposed on later requests, explaining the TTFT degradation across workloads in~\S\ref{sec:obs1}.
Avoiding both requires adapting the weight of extra prefill to changing backlogs and uncached tokens, which in turn requires accounting for queueing externality.

\subsection{Routing Objective and Challenges}
\label{sec:backlog}

Together, \S\ref{sec:obs1}--\S\ref{sec:determinants} show that the TTFT gaps across policies stem from queueing time, which accumulates from the queueing externality that existing policies ignore.
\begin{insightbox}
\textbf{Insight.} To reduce total TTFT, prefill routing should shift from treating each request only as a victim of existing backlogs to minimizing the queueing externality it imposes as a culprit.
\end{insightbox}
Turning this insight into a routing policy poses two challenges.
First, the router must quantify the queueing externality that adding $m_{r,p}$ uncached tokens to backlog $W_p$ imposes on later requests.
Second, queueing externality depends on later requests that have not yet arrived.
Moreover, the arrival rate at each instance depends circularly on following decisions.
In \S\ref{sec:backlog-cost}, we address the first challenge with an analytical queueing model.
In \S\ref{sec:rule}, we address the second challenge under a reference policy~\cite{hyytia2012size} in which the dependence on unknown future arrivals cancels across candidate instances.

\section{Design}
\label{sec:design}

\subsection{Queueing Externality Model}
\label{sec:backlog-cost}

To address the first challenge~(\S\ref{sec:backlog}), we quantify the queueing externality of adding $m_{r,p}$ uncached tokens to backlog $W_p$.
We model each instance $p$ as a work-conserving First-Come-First-Served~(FCFS) queue that drains uncached tokens at service rate $\mu$.
An arriving request $r$ on $p$ therefore waits $W_p/\mu$ behind the current backlog $W_p$ and executes for $m_{r,p}/\mu$.

\begin{figure}[t]
\centering
\includegraphics[width=\columnwidth]{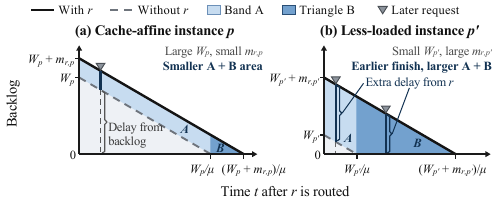}
\caption{\label{fig:curves} Backlog trajectories with and without request $r$ on (a) cache-affine instance $p$ and (b) less-loaded instance $p'$. The shaded area between the curves, consisting of band A ($W_p m_{r,p}$) and triangle B ($m_{r,p}^2/2$), determines the queueing externality of $r$.}
\end{figure}

\paragraph{Queueing cost of a backlog.}
Ignoring the uncached tokens of later requests, the existing backlog $W_p$ drains linearly as $W_p(t) = W_p - \mu t$ until $t = W_p/\mu$.
Suppose later requests arrive at instance $p$ at rate $\lambda_p$.
A later request arriving at time $t \le W_p/\mu$ waits $W_p(t)/\mu$ behind this backlog.
Later requests arriving before $W_p$ drains therefore incur a total delay of
\begin{equation}
  \label{eq:wait-integral}
  \int_0^{W_p/\mu} \lambda_p\,\frac{W_p - \mu t}{\mu}\,dt
  = \frac{\lambda_p}{\mu^2}\cdot\frac{W_p^2}{2}.
\end{equation}
Geometrically, Equation~\eqref{eq:wait-integral} equals $\lambda_p/\mu$ times the triangular area under $W_p(t)$~(Figure~\ref{fig:curves}(a)).
This delay increases quadratically with $W_p$ because draining $W_p$ takes $W_p/\mu$, during which $\lambda_p W_p/\mu$ later requests arrive and wait $W_p/(2\mu)$ on average behind $W_p$.

Under ongoing traffic, later requests also add uncached tokens of their own.
Let $\rho_p = \lambda_p \bar m_p/\mu$ denote the utilization of instance $p$, where $\bar m_p$ is the mean uncached tokens per request on $p$.
In expectation, for $\rho_p < 1$, the backlog drains at net rate $\mu(1 - \rho_p)$~\cite{jacobovic2024externalities}.
This slower net drain scales the delay in Equation~\eqref{eq:wait-integral} by $1/(1 - \rho_p)$ to yield the queueing cost
\begin{equation}
  \label{eq:backlog-cost}
  c_p\,\frac{W_p^2}{2}, \qquad c_p = \frac{\lambda_p}{\mu^2(1 - \rho_p)}.
\end{equation}
The queueing cost remains quadratic in $W_p$.
Higher load raises only the coefficient $c_p$ as $\rho_p$ approaches $1$.
Across the pool, the total queueing cost of current backlogs is $\sum_p c_p W_p^2/2$.
At equal $c_p$, a backlog on a single instance imposes twice the delay of the same backlog split evenly across two instances.
The router should therefore minimize $\sum_p c_p W_p^2/2$ rather than total backlog $\sum_p W_p$.

\paragraph{Queueing externality of a routing decision.}
When the router routes request $r$ to instance $p$, the backlog of $p$ rises from $W_p$ to $W_p + m_{r,p}$.
Whereas Equation~\eqref{eq:backlog-cost} gives the total queueing cost of the existing backlog $W_p$, the queueing externality of this decision is the resulting increase in that cost:
\begin{equation}
  \label{eq:externality}
  c_p\,\frac{(W_p + m_{r,p})^2 - W_p^2}{2}
  = c_p\left(W_p m_{r,p} + \frac{m_{r,p}^2}{2}\right).
\end{equation}
In an FCFS M/G/1 queue, Equation~\eqref{eq:externality} gives the exact mean queueing externality of a routing decision~\cite{jacobovic2024externalities}.
Figure~\ref{fig:curves} depicts the two terms inside Equation~\eqref{eq:externality} as the shaded area between the backlog trajectories with and without $r$:
\begin{itemize}
\item \textbf{Band A ($W_p m_{r,p}$).}
  Every later request arriving before $W_p$ drains waits an extra $m_{r,p}/\mu$ behind all $m_{r,p}$ tokens of $r$.
  With a larger backlog $W_p$ from earlier decisions, more later requests incur this delay of $m_{r,p}/\mu$.

\item \textbf{Triangle B ($m_{r,p}^2/2$).}
  Every later request arriving while $r$ executes waits only for the remaining tokens of $r$, adding $m_{r,p}/(2\mu)$ of delay on average.
  With more uncached tokens $m_{r,p}$, request $r$ executes longer, so more later requests arrive during execution and each waits longer behind $r$.
\end{itemize}

\paragraph{Decision-level delay on later requests.}
Up to the load factor $1/(1-\rho_p)$, Equation~\eqref{eq:externality} factors into the number of delayed later requests and the delay per request:
\begin{equation}
  \label{eq:factorization}
  \frac{\lambda_p}{\mu^2}\left(W_p m_{r,p} + \frac{m_{r,p}^2}{2}\right) =
  \underbrace{\lambda_p\,\frac{W_p + m_{r,p}/2}{\mu}}_{\text{requests delayed}}
  \times
  \underbrace{\frac{m_{r,p}}{\mu}}_{\text{delay of each}} .
\end{equation}
Cache affinity reduces $m_{r,p}$, limiting both the delay $m_{r,p}/\mu$ imposed on each delayed request and the number of later requests that arrive while $r$ executes.
Load balance reduces $W_p$, limiting the number of later requests that arrive while $r$ queues.
In Equation~\eqref{eq:factorization}, $\lambda_p W_p/\mu$ corresponds to $N_r$ and $\lambda_p m_{r,p}/(2\mu)$ corresponds to $\frac{1}{2}N_r^\prime$ from \S\ref{sec:externality}.
Consistent with Figure~\ref{fig:amount-placement}, this modeled queueing externality rises with both $W_p$ and $m_{r,p}$, and increases asymmetrically because $m_{r,p}$ enters both factors.

\paragraph{Pool-level amplification under local and global backlogs.}
Equations~\eqref{eq:backlog-cost}--\eqref{eq:externality} also show why both local and global backlogs amplify queueing delay across the pool~(\S\ref{sec:externality}).
When a policy overloads a cache-affine hotspot and accumulates a local backlog, the larger $W_p$ raises the queueing cost $c_p W_p^2/2$ quadratically.
Conversely, when a policy over-diverts requests to less-loaded instances, computing extra uncached tokens raises $W_p$ across instances, inflating the total queueing cost $\sum_p c_p W_p^2/2$.

\subsection{The \ours Routing Rule}
\label{sec:rule}

To address the second challenge~(\S\ref{sec:backlog}), the router must compare Equation~\eqref{eq:externality} across instances without observing later requests.
In Equation~\eqref{eq:externality}, however, the coefficient $c_p$ depends on the future arrival rate $\lambda_p$ and utilization $\rho_p$ of instance $p$.
Because following decisions determine $\lambda_p$ and $\rho_p$, a direct calculation of $c_p$ is circular.

\paragraph{Comparing instances under a reference policy.}
We resolve this circularity by comparing candidate instances under a reference policy that routes every later request uniformly at random~\cite{hyytia2012size}.
Under this reference policy, every instance has the same expected arrival rate $\lambda_p$ and utilization $\rho_p$ in steady state.
All instances therefore share a common coefficient $c_p = c$.
Although actual routing is asymmetric due to cache affinity, we use this reference policy instead of estimating $\lambda_p$ and $\rho_p$ online for three reasons.
First, following decisions themselves alter $\lambda_p$ and $\rho_p$.
Second, bursty traffic makes the estimation window a tunable parameter.
Third, near saturation, the factor $1/(1 - \rho_p)$ amplifies estimation errors.

\paragraph{Coefficient cancellation and routing rule.}
Following the insight in \S\ref{sec:backlog}, \ours minimizes the modeled queueing externality in Equation~\eqref{eq:externality}.
Because all instances share the same positive coefficient $c_p = c$, the common factor $c/2$ cancels across candidate instances.
\ours therefore routes request $r$ to the instance with the smallest routing cost:
\begin{insightbox}
\begin{equation}
  \label{eq:rule}
  \textbf{\ours:}\quad p^* = \arg\min_p \left(2 W_p m_{r,p} + m_{r,p}^2\right).
\end{equation}
\end{insightbox}
Equation~\eqref{eq:rule} requires only the uncached tokens $m_{r,p}$ and the current backlog $W_p$ on each candidate instance, with no prediction of future arrivals, no estimate of the service rate $\mu$, and no tunable parameter.

\paragraph{Omitted prefill completion time.}
For a single routing decision given fixed existing backlogs, minimizing the TTFT of $r$ and later requests under the reference policy would also add the prefill completion time $(W_p + m_{r,p})/\mu$ of $r$ to Equation~\eqref{eq:externality}~\cite{hyytia2012size}, reintroducing the unknown coefficient $c$ between the two terms.
In our model, the ratio of the queueing externality in Equation~\eqref{eq:externality} to the omitted prefill completion time of $r$ is
\begin{equation}
  \label{eq:omitted-ratio}
  \frac{\lambda_p}{2\mu(1-\rho_p)}\cdot\frac{2W_p m_{r,p} + m_{r,p}^2}{W_p + m_{r,p}}.
\end{equation}
This ratio increases with utilization $\rho_p$, backlog $W_p$, and uncached tokens $m_{r,p}$.
At moderate to high load, queueing externality dominates the omitted prefill completion time.
At low load with brief queueing, execution dominates TTFT.
In that regime, \ours keeps requests on cache-affine instances across a wider backlog range than \polEFT.
Even then, this choice changes TTFT little because backlogs remain small~(\S\ref{sec:eval-ttft}).

\paragraph{Potential function and throughput optimality.}
We define the backlog potential
\begin{equation}
  \label{eq:potential}
  \Phi = \frac{1}{2}\sum_p W_p^2.
\end{equation}
With a common $c$, $c\Phi$ equals the total queueing cost of current backlogs in Equation~\eqref{eq:backlog-cost}.
Because $(W_p + m_{r,p})^2 - W_p^2 = 2 W_p m_{r,p} + m_{r,p}^2$, \ours selects the instance where the sum of squared backlogs increases the least, minimizing the increase in $\Phi$~\cite{stolyar2005optimal}.
In Appendix~\ref{app:proof} in the supplementary material, we prove that \ours is throughput-optimal~\cite{stolyar2004maxweight} under a given cache state.
Specifically, \ours keeps the long-run time-averaged expected backlog bounded for every arrival rate strictly inside the capacity region.

\subsection{Adaptive Weight and Backlog Control}
\label{sec:implies}

The routing cost $2W_p m_{r,p} + m_{r,p}^2$ in Equation~\eqref{eq:rule} determines how \ours trades cache affinity against load balance.
We examine how this cost adapts the weight of extra prefill and limits both forms of backlog~(\S\ref{sec:determinants}).

\paragraph{Adaptive weight of extra prefill.}
At the margin, one extra uncached token raises the routing cost in Equation~\eqref{eq:rule} by $2(W_p + m_{r,p})$.
By contrast, one extra token of backlog raises this cost by $2m_{r,p}$, independently of $W_p$.
The marginal weight of extra prefill under \ours is therefore $(W_p + m_{r,p})/m_{r,p} = 1 + W_p/m_{r,p}$ tokens of backlog per extra uncached token.
As the workload changes, variations in backlog $W_p$ and uncached tokens $m_{r,p}$ shift the ratio $W_p/m_{r,p}$~(\S\ref{sec:determinants}).
Rather than staying static, this weight therefore adapts to both $W_p$ and $m_{r,p}$.
Under existing policies, by contrast, this weight remains static throughout the run.

This difference determines when a routing policy diverts request $r$ from its cache-affine instance $p$ to a less-loaded instance $p'$ with $W_p > W_{p'}$ and $m_{r,p} < m_{r,p'}$~(Figure~\ref{fig:curves}):
\begin{itemize}
\item \polEFT diverts request $r$ to $p'$ as soon as $W_p - W_{p'} > m_{r,p'} - m_{r,p}$.
  Because this condition depends only on the backlog gap, \polEFT keeps diverting requests even when backlogs across all instances are large.
\item \ours diverts request $r$ to $p'$ only when $2W_p m_{r,p} + m_{r,p}^2 > 2W_{p'} m_{r,p'} + m_{r,p'}^2$.
  When $W_{p'}$ is small, a smaller backlog gap suffices for \ours to divert $r$ away from a hotspot.
  As backlogs increase, \ours requires a larger backlog gap to justify each extra uncached token, favoring cache affinity by retaining $r$ on its cache-affine instance $p$.
\end{itemize}

\paragraph{Global and local backlog control.}
The routing cost of \ours limits both forms of backlog.
We decompose the routing cost across the $n$ instances with mean backlog $\bar W$ into a mean term and a deviation term:
\begin{equation}
\label{eq:mean-deviation}
\begin{aligned}
  2 W_p m_{r,p} + m_{r,p}^2 ={}& \left[2 m_{r,p} \bar W + \frac{m_{r,p}^2}{n}\right] \\
  + & \left[2 m_{r,p} (W_p - \bar W) + m_{r,p}^2\left(1 - \frac{1}{n}\right)\right].
\end{aligned}
\end{equation}
These two terms have the following properties:
\begin{itemize}
    \item \textbf{The mean term limits the global backlog by penalizing extra uncached tokens.}
    The mean term captures how adding $m_{r,p}$ uncached tokens raises the mean backlog $\bar W$ across the pool.
    Because this term scales $m_{r,p}$ by $2\bar W$, a larger mean backlog $\bar W$ raises the routing cost of every extra uncached token.

    \item \textbf{The deviation term limits the local backlog by penalizing imbalance.}
    The deviation term tracks the backlog imbalance across instances.
    An instance above the mean~($W_p > \bar W$) incurs a positive deviation term that increases with $W_p - \bar W$.
    Conversely, an instance below the mean~($W_p < \bar W$) yields a negative deviation term whenever $m_{r,p}(1 - 1/n) < 2(\bar W - W_p)$, favoring diversion away from hotspots to prevent a local backlog.
\end{itemize}

\subsection{Routing Example}
\label{sec:example}

\begin{figure}[t]
\centering
\includegraphics[width=\columnwidth]{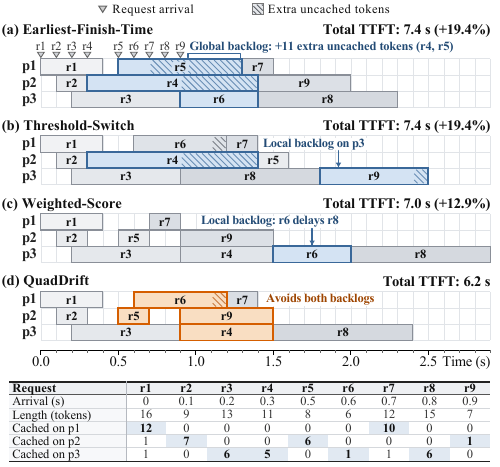}
\caption{\label{fig:example} Routing example under existing policies and \ours (10~tokens/s per instance). (a) \polEFT diverts r4 and raises the global backlog, (b, c) \polTS and \polWS route r9 and r6 to hotspot p3 and create a local backlog, and (d) \ours avoids both.}
\end{figure}

Figure~\ref{fig:example} compares \ours with the existing policies.
The existing policies illustrate both forms of backlog~(\S\ref{sec:determinants}).
In Figure~\ref{fig:example}(a), \polEFT diverts r4 from its cache-affine instance p3 to less-loaded instance p2 so that r4 finishes 0.1~s earlier.
Because p2 must compute 5 extra uncached tokens for r4, p2 remains busy when r5 arrives, causing \polEFT to divert r5 to p1 for 6 more extra uncached tokens.
These 11 extra uncached tokens raise the global backlog.
In Figure~\ref{fig:example}(b), \polTS routes r9 to p3 because p3 has the fewest outstanding requests~($1$ vs.\ $2$) despite its 9-token backlog.
In Figure~\ref{fig:example}(c), \polWS keeps r6 on p3 despite its 9-token backlog to save 1~token of computation.
Both decisions thus create a local backlog on p3.

In Figure~\ref{fig:example}(d), \ours avoids both backlogs by minimizing $2W_p m_{r,p} + m_{r,p}^2$.
At $t = 0.3$~s, \ours keeps r4 on p3 (routing cost $2\cdot 6\cdot 6 + 6^2 = 108$ vs.\ $11^2 = 121$ on less-loaded instance p2).
This decision avoids the extra uncached tokens that raise the global backlog.
At $t = 0.6$~s, \ours diverts r6 from p3 to less-loaded instance p1 (routing cost $36$ vs.\ $115$ on p3).
At $t = 0.9$~s, \ours routes r9 to its idle cache-affine instance p2.
Both decisions avoid accumulating a local backlog on p3.
As a result, \ours achieves a total TTFT of 6.2~s, compared to 7.0~s (12.9\% higher) under \polWS and 7.4~s (19.4\% higher) under \polEFT and \polTS.

\section{Implementation}
\label{sec:impl}

We implement \ours in the PD router of sgl-model-gateway~\cite{sglgateway}~(SGLang 0.5.21).\footnote{We used AI coding tools to assist with the implementation and reviewed and verified the resulting code.}
\ours requires only two router-side inputs: the uncached tokens $m_{r,p}$ and the current backlog $W_p$ of each candidate instance.

\paragraph{Uncached tokens $m_{r,p}$.}
The router counts both $m_{r,p}$ and $W_p$ in characters by reusing the character radix tree of sgl-model-gateway.
This tree indexes the prompt text routed to each instance with LRU eviction.
A single traversal along the prompt of $r$ returns the matched prefix length on every instance.
The router counts prefix matches in full 1,024-character blocks to align with instance KV pages~\cite{kwon2023vllm, zheng2024sglang}.
The router then subtracts each matched length from the prompt length to obtain $m_{r,p}$.
Since the router does not observe KV-page evictions inside instances, $m_{r,p}$ is an estimate.
The routing cost $2W_p m_{r,p} + m_{r,p}^2$ is homogeneous of degree two, so any constant character-to-token ratio cancels across candidate instances in Equation~\eqref{eq:rule}.

\paragraph{Backlog $W_p$.}
Instead of polling instances, the router tracks $W_p$ locally.
Upon routing request $r$ to instance $p$, the router adds $m_{r,p}$ to $W_p$.
When the prefill response returns or the request fails, the router deducts $m_{r,p}$ from $W_p$.
Unlike the continuous drain in \S\ref{sec:backlog-cost}, this router-side counter decreases upon prefill completion rather than during execution.
In return, this counter captures queued requests without polling delay.
With a single lock, the router reads all $W_p$, evaluates Equation~\eqref{eq:rule} in $O(n)$ time, and updates the selected $W_p$.
This lock ensures that concurrent routing decisions observe earlier updates to $W_p$ rather than a stale state.

\section{Evaluation}
\label{sec:eval}

\subsection{Experimental Setup}
\label{sec:eval-setup}

\paragraph{Testbeds and production cluster.}
We evaluate \ours on two testbeds serving DeepSeek-V4-Flash~\cite{deepseekai2026deepseekv4}: the 16-GPU testbed from \S\ref{sec:setup}~(six prefill and two decode instances) and a 32-GPU testbed~(twelve prefill and four decode instances).
In addition, we deploy \ours in a production cluster serving GLM-5.2~\cite{glm5team2026glm5} across hundreds of GPUs~(\S\ref{sec:eval-prod}).

\paragraph{Traces.}
We replay five real traces recorded from 9:00 through the end of the day at our production gateway~(Table~\ref{tab:traces}).
Traces A--C have shorter prompts, with means of 9.6k--18.9k tokens.
By contrast, Traces D--E have longer prompts, with means of 45.2k--52.0k tokens.
We replay Traces A--D on the 16-GPU testbed and Trace E on the 32-GPU testbed.
We follow the trace-replay setup in \S\ref{sec:setup} across the replay speeds in Table~\ref{tab:traces}.

\paragraph{Baselines.}
We compare \ours against the representative existing policies in \S\ref{sec:setup}~\cite{sglgateway, llmd2025, nvidia2025dynamo}.
Like \ours, \polEFT has no tunable parameter.
For \polTS and \polWS, we use a simulator to select two candidate settings of $\theta$ or $w$ per trace and evaluate both on the testbed at every arrival rate.
As in \S\ref{sec:obs1}, we report the setting with the lower P90 TTFT as the best parameter setting for each workload.

\begin{table}[t]
\centering
\footnotesize
\setlength{\tabcolsep}{3pt}
\caption{\label{tab:traces} Summary of evaluation traces, showing prompt length (P50, P90, and mean), replay speeds, and corresponding arrival rates.}
\begin{tabular*}{\columnwidth}{@{\hspace{4pt}}l@{\extracolsep{\fill}}rrrrr@{\hspace{4pt}}}
\hline
Trace & P50 & P90 & Mean & Replay speed ($\times$) & Arrival rate (req/s) \\
\hline
A & 4.9k & 50.9k & 18.9k & 2.75--3.75 & 8.1--11.0 \\
B & 2.6k & 27.4k & 9.6k & 2.75--3.75 & 10.5--14.4 \\
C & 3.3k & 55.6k & 18.9k & 2--3 & 5.5--8.2 \\
D & 41.8k & 111.3k & 52.0k & 2--6 & 1.4--4.2 \\
E & 35.8k & 88.5k & 45.2k & 15--23 & 7.0--10.7 \\
\hline
\end{tabular*}

\end{table}

\subsection{Overall Performance}
\label{sec:eval-ttft}

\begin{figure*}[t]
\centering
\includegraphics[width=\textwidth]{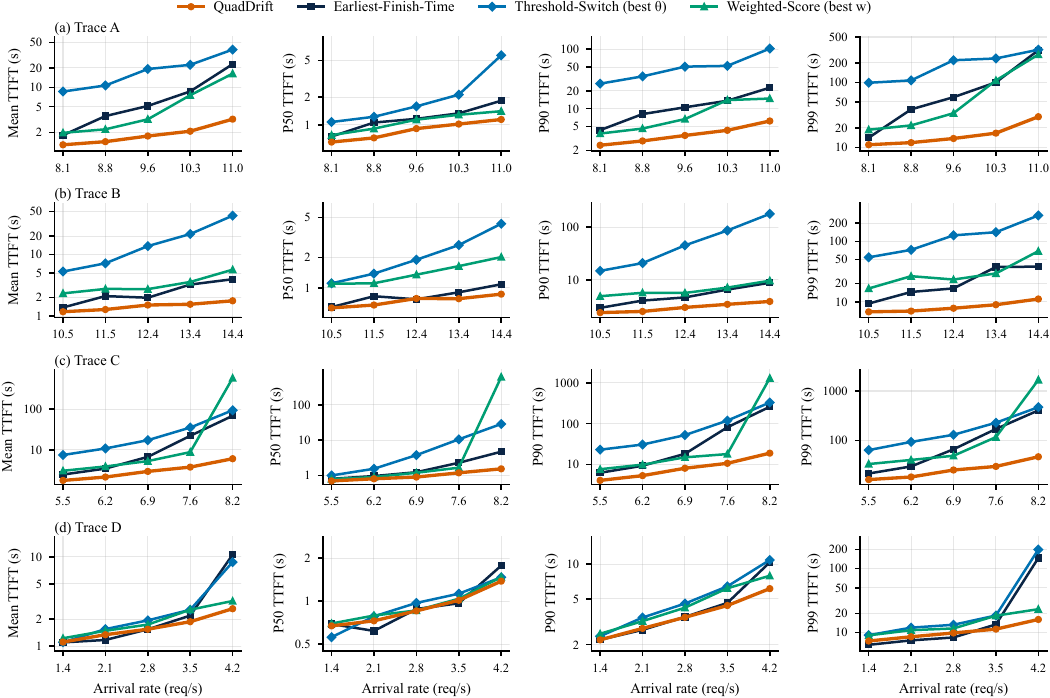}
\caption{\label{fig:eval-ttft} Mean, P50, P90, and P99 TTFT across arrival rates on the 16-GPU testbed (log scale) for (a)--(d) Traces A--D.}
\end{figure*}

Figure~\ref{fig:eval-ttft} reports mean, P50, P90, and P99 TTFT across Traces A--D on the 16-GPU testbed.

\paragraph{\ours reduces TTFT further as load rises.}
On Traces A--C, \ours achieves the lowest mean and P90 TTFT at every arrival rate.
At the lowest arrival rates, the best baseline incurs $1.2$--$1.4\times$ the mean TTFT of \ours.
At the highest arrival rates, this ratio widens to $2.2$--$11.5\times$ in mean TTFT and $2.3$--$13.6\times$ in P90 TTFT.
Under higher load, queueing time increases and accounts for a larger fraction of TTFT~(\S\ref{sec:obs1}).
Because \ours minimizes modeled queueing externality, its TTFT reduction widens as baselines approach saturation.
This widening gap is also consistent with the throughput optimality of \ours~(\S\ref{sec:rule}).

\paragraph{The TTFT reduction of \ours is larger at the tail.}
At the lowest arrival rates of Traces A--C, the best baseline incurs $1.0$--$1.1\times$ the P50 TTFT and $1.3$--$1.4\times$ the P99 TTFT of \ours.
At the highest arrival rates, this ratio increases to $1.2$--$3.0\times$ at P50 and $3.4$--$9.1\times$ at P99.
Because the term $2W_p m_{r,p}$ increases with $W_p$~(\S\ref{sec:implies}), \ours diverts requests away from the large backlogs that drive P99 TTFT.

\paragraph{At low load, \ours trails the best baseline slightly.}
On Trace D up to 2.8~req/s, brief queueing leaves execution as the main part of TTFT.
Because \ours omits the prefill completion time of the request being routed, it keeps more requests on cache-affine instances at low load~(\S\ref{sec:rule}).
At 2.8~req/s, \ours reaches a hit ratio of 0.89, compared to 0.85 under \polEFT.
Across 1.4--2.8~req/s on Trace D, \ours incurs $1.0$--$1.1\times$ the mean and $1.1$--$1.2\times$ the P99 TTFT of the best baseline.
Once the arrival rate reaches 3.5~req/s and queueing increases, however, \ours achieves the lowest mean and P90 TTFT.

\paragraph{\ours requires no parameter tuning.}
Across Traces A--D, the best parameter settings of \polTS and \polWS shift from $0.3$ to $0.7$ for $\theta$ and from $0.1$ to $0.5$ for $w$.
Parameter-free \polEFT avoids tuning yet trails \ours as the workload varies because its weight of extra prefill remains fixed at $1$~(\S\ref{sec:implies}).
By adapting this weight to $W_p$ and $m_{r,p}$, \ours outperforms even per-workload tuned baselines across diverse workloads.

\subsection{Scaling and SLO Attainment}
\label{sec:eval-scale}

\begin{figure}[t]
\centering
\includegraphics[width=\columnwidth]{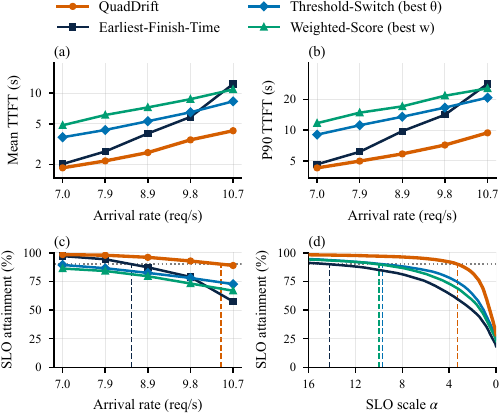}
\caption{\label{fig:eval-ttft-12p4d} Trace E on the 32-GPU testbed: (a) mean and (b) P90 TTFT (log scale), and TTFT SLO attainment (c) across arrival rates at $\alpha = 3$ and (d) across SLO scales $\alpha$ at 10.7~req/s (dotted lines mark 90\% attainment).}
\end{figure}

On Trace E on the 32-GPU testbed~(Figure~\ref{fig:eval-ttft-12p4d}(a, b)), \ours achieves the lowest mean and P90 TTFT at every arrival rate.
At 10.7~req/s, the best baseline incurs $1.9\times$ the mean and $2.2\times$ the P90 TTFT of \ours.
Figure~\ref{fig:eval-ttft-12p4d}(c, d) reports SLO attainment under $\mathrm{TTFT} \le \alpha \cdot t_{\mathrm{exec}}(L_r) + 1\text{~s}$, where $t_{\mathrm{exec}}(L_r)$ is the standalone prefill execution time for prompt length $L_r$.
At $\alpha = 3$~(Figure~\ref{fig:eval-ttft-12p4d}(c)), \ours sustains at least 90\% attainment up to 10.46~req/s~($1.23\times$ the 8.50~req/s of \polEFT), whereas \polTS and \polWS remain below 90\%.
At 10.7~req/s~(Figure~\ref{fig:eval-ttft-12p4d}(d)), 90\% attainment requires a minimum $\alpha$ of $3.3$ under \ours versus $9.7$--$14.2$ under the baselines~($2.9$--$4.3\times$).
In summary, \ours retains its TTFT gains as the prefill pool scales and serves $1.23\times$ higher load or meets a $2.9\times$ tighter SLO.

\subsection{Queueing Externality Breakdown}
\label{sec:eval-mech}

To identify the source of these TTFT reductions and SLO gains, we analyze Trace E at 8.9~req/s across routing decisions, decision-level externality, and pool-level backlogs~(\S\ref{sec:determinants}).

\begin{table}[t]
\centering
\footnotesize
\setlength{\tabcolsep}{3pt}
\caption{\label{tab:eval-mech} Per-request mean TTFT, queueing time, execution time, number of later requests held back during execution ($N_r^\prime$), backlog at entry ($W_p$), and number of later requests held back during queueing ($N_r$) on Trace E at 8.9~req/s.}
\begin{tabular*}{\columnwidth}{@{\hspace{4pt}}l@{\extracolsep{\fill}}rrrrrr@{\hspace{4pt}}}
\hline
Policy & TTFT & Queue & Execution & $N_r^\prime$ & $W_p$ & $N_r$ \\
 & (s) & (s) & (s) & & (k) & \\
\hline
\ours{} & 2.62 & 0.70 & 1.08 & 1.0 & 21.1 & 1.3 \\
\polEFT{} & 4.03 & 1.39 & 1.75 & 1.3 & 36.1 & 2.8 \\
\polTS{} & 5.31 & 2.81 & 1.45 & 1.3 & 62.4 & 4.6 \\
\polWS{} & 7.25 & 4.61 & 1.53 & 1.7 & 87.1 & 7.0 \\
\hline
\end{tabular*}

\end{table}

\begin{figure}[t]
\centering
\includegraphics[width=\columnwidth]{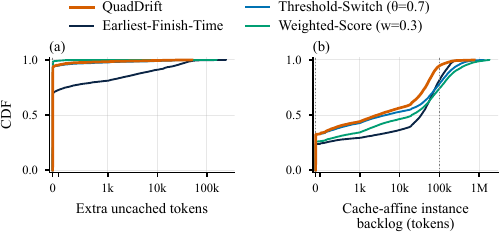}
\caption{\label{fig:eval-rootcause} CDFs over routing decisions of (a) extra uncached tokens on the selected instance relative to the cache-affine instance and (b) the backlog on the cache-affine instance on Trace E at 8.9~req/s.}
\end{figure}

\begin{figure}[t]
\centering
\includegraphics[width=\columnwidth]{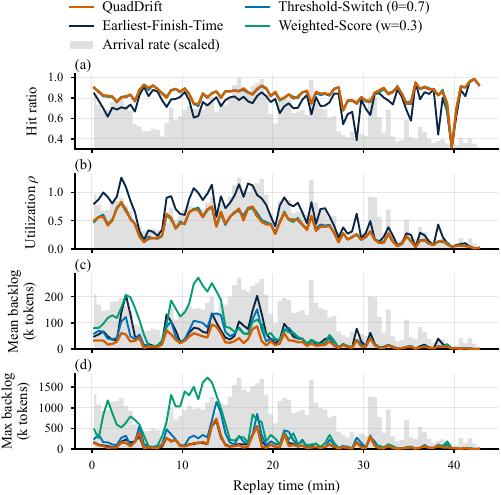}
\caption{\label{fig:eval-timeseries} (a) Hit ratio, (b) utilization $\rho$, (c) mean backlog, and (d) maximum backlog across instances on Trace E at 8.9~req/s.}
\end{figure}

\paragraph{\ours avoids both over-diversion and under-diversion.}
Figure~\ref{fig:eval-rootcause} quantifies over-diversion by the extra uncached tokens on the selected instance and under-diversion by the backlog on the cache-affine instance.
Under \polEFT, a substantial fraction of requests incur more than $1$k extra uncached tokens after diversion.
Conversely, \polTS and \polWS keep routing requests to hotspots, where the backlog on the cache-affine instance exceeds $100$k tokens for 22\% and 26\% of requests, respectively.
Under \ours, only 2\% of requests incur more than $1$k extra uncached tokens, and the backlog on the cache-affine instance exceeds $100$k tokens for only 5\% of requests.
Because \ours adapts the weight of extra prefill to current backlogs and uncached tokens, it diverts a request only when the backlog gap between its cache-affine instance and a less-loaded instance justifies computing the extra uncached tokens there~(\S\ref{sec:implies}).

\paragraph{\ours reduces queueing delay by minimizing queueing externality.}
Table~\ref{tab:eval-mech} quantifies queueing externality and the resulting latency on Trace E~(\S\ref{sec:determinants}).
Under \ours, each request holds back $N_r + N_r^\prime = 2.3$ later requests on average by up to 1.08~s each, compared to 4.1--8.7 later requests by up to 1.45--1.75~s each under the baselines.
As a result, \ours reduces mean queueing time to 0.70~s (vs.\ 1.39--4.61~s) and mean TTFT to 2.62~s (vs.\ 4.03--7.25~s).

\paragraph{\ours limits both global and local backlogs.}
Figure~\ref{fig:eval-timeseries} tracks pool state over time to examine global and local backlog accumulation~(\S\ref{sec:determinants}).
\polEFT yields the lowest hit ratio among the four policies~(Figure~\ref{fig:eval-timeseries}(a)).
The resulting extra uncached tokens push utilization $\rho$ above $1$ during arrival peaks~(Figure~\ref{fig:eval-timeseries}(b)).
\polEFT thus creates a global backlog with a higher mean backlog than \ours in nearly every window~(Figure~\ref{fig:eval-timeseries}(c)).
Conversely, \polTS and \polWS achieve a hit ratio and utilization comparable to those under \ours, yet both create a local backlog whose maximum exceeds that under \ours~(Figure~\ref{fig:eval-timeseries}(d)).
\ours achieves the lowest mean backlog across almost all windows while keeping its maximum backlog close to that of \polEFT.
By limiting both forms of backlog across the pool, \ours in turn reduces the queueing delay imposed on later requests.

\subsection{Production Deployment}
\label{sec:eval-prod}

We deployed \ours in a production cluster that serves GLM-5.2~\cite{glm5team2026glm5} on hundreds of GPUs.
We omit its detailed configuration for confidentiality.
\ours went live on a Wednesday in November 2026.
Before the rollout, Monday and Tuesday ran the previous router (a combination of \polTS and \polWS).
After the rollout, Thursday and Friday ran \ours.
All four days had a similar arrival rate and traffic profile.
No cluster component other than the router changed during that week.

\begin{figure}[t]
\centering
\includegraphics[width=\columnwidth]{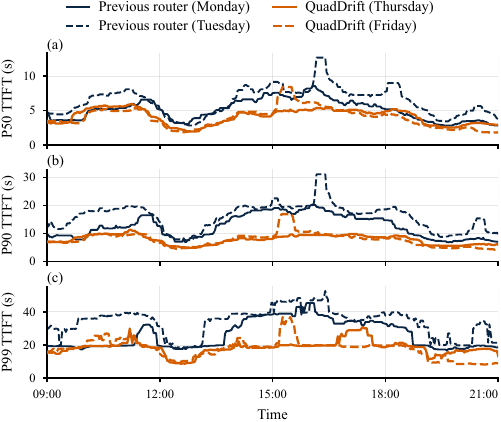}
\caption{\label{fig:eval-production} Production TTFT across two days under the previous router~(Monday--Tuesday) and two days under \ours~(Thursday--Friday): (a) P50, (b) P90, and (c) P99.}
\end{figure}

Figure~\ref{fig:eval-production} plots the P50, P90, and P99 TTFT across windows during the peak period (9:00--21:00) on all four days.
We summarize each router by the median of its window values across the two days.
Compared with the previous router, \ours reduces median P50 TTFT by 28\% (5.7~s to 4.1~s).
At the tail, \ours reduces median P90 TTFT by 49\% (15.2~s to 7.8~s) and median P99 TTFT by 42\% (32.5~s to 18.8~s).
Consistent with \S\ref{sec:eval-ttft}, the TTFT reduction is larger at P90 and P99 than at P50.
\ours achieves these results in production without any tunable parameter.

\section{Discussion}
\label{sec:discussion}

\paragraph{PD-colocated deployments.}
In PD-colocated serving~\cite{yu2022orca, kwon2023vllm, agrawal2024sarathi}, decode batches share GPU computation with prefill on each instance.
The prefill service rate then varies with decode load rather than remaining constant at $\mu$~(\S\ref{sec:backlog-cost}).
We leave the extension of \ours to PD-colocated deployments for future work.

\paragraph{Heterogeneous instances.}
Our derivation in \S\ref{sec:backlog-cost} assumes a uniform service rate $\mu$ across prefill instances.
Under heterogeneous rates $\mu_p$, instance $p$ drains $W_p$ in $W_p/\mu_p$ and $m_{r,p}$ in $m_{r,p}/\mu_p$.
To support heterogeneous pools~\cite{jiang2024hexgen, mei2025helix}, the router must estimate per-instance service rates $\mu_p$ and convert $W_p$ and $m_{r,p}$ into time units.

\paragraph{Future value of cached prefixes.}
\ours treats the current cache state as given~(\S\ref{sec:rule}).
The router does not estimate the number of later requests that will reuse a newly cached prefix.
If the router diverts a request with a hot prefix to another instance~\cite{qin2025mooncake}, that instance caches the prefix for later requests.
However, online estimation of prefix popularity introduces prediction windows and tunable parameters.
We leave cache-popularity estimation for future work.

\section{Related Work}
\label{sec:related}

\paragraph{LLM serving, prefix caching, and PD disaggregation.}
Instance-level serving systems improve inference throughput and latency~\cite{kwon2023vllm, yu2022orca, agrawal2024sarathi, zhu2025nanoflow, wu2024loongserve}. 
KV-cache reuse systems reduce prefill computation by reusing KV states from earlier requests~\cite{zheng2024sglang, gao2024cachedattention, yao2025cacheblend}. 
PD disaggregation runs prefill and decode on separate instances to reduce latency~\cite{zhong2024distserve, patel2024splitwise, wang2026prefill}. 
Dedicated storage and transfer systems store and move KV states across these instances~\cite{qin2025mooncake, xie2026strata, liu2024cachegen}. 
These systems focus on instance-level execution, disaggregation architecture, or KV-cache management; \ours is complementary and addresses prefill routing across instances with separate prefix caches.

\paragraph{LLM request routing.}
Routers for LLM serving select an instance by its prefix cache and load in both PD-colocated and PD-disaggregated deployments.
Examples include sgl-model-gateway~\cite{sglgateway}, AIBrix~\cite{aibrix2025}, llm-d~\cite{llmd2025}, Dynamo~\cite{nvidia2025dynamo}, LMETRIC~\cite{zhang2026simple}, Mooncake~\cite{qin2025mooncake}, Llumnix~\cite{sun2024llumnix}, Preble~\cite{yin2025preble}, DualMap~\cite{yuan2026dualmap}, and LBGR+RLT~\cite{wu2026randomization}.
However, these policies either treat the arriving request only as a victim or rely on hand-tuned parameters, keeping the weight of extra prefill static~(\S\ref{sec:determinants}).
By contrast, \ours minimizes modeled queueing externality to adapt this weight to current backlogs and uncached tokens without tunable parameters.

\paragraph{Queueing externality in routing.}
In queueing theory, the externality of a customer is the delay imposed on later customers~\cite{haviv1998externalities, roughgarden2002how, mackie1995pricing}.
Prior work characterizes this externality in FCFS queues~\cite{jacobovic2024externalities} and derives routing rules via a reference policy~\cite{hyytia2012size} and Lyapunov drift minimization~\cite{stolyar2005optimal}.
In LLM serving, Vesta~\cite{zou2026vesta} prices extra prefill and KV transfer via externality for agentic sessions, but relies on empirically tuned parameters.
In contrast, \ours builds on these foundations to provide a parameter-free, prediction-free prefill routing policy for disaggregated LLM serving that is provably throughput-optimal under a given cache state.

\section{Conclusion}
\label{sec:conclusion}

This paper attributes the high TTFT of existing prefill routing policies in PD-disaggregated LLM serving to treating the request being routed only as a victim while ignoring the queueing externality it imposes as a culprit.
To address this limitation, we present \ours, a parameter-free prefill routing policy that minimizes modeled queueing externality by selecting the instance with the smallest increase in the sum of squared backlogs.
This rule adapts the weight of extra prefill to current backlogs and uncached tokens without predicting future arrivals, thereby limiting both local and global backlogs.
We further prove that \ours is throughput-optimal under a given cache state.
Across production traces on 16- and 32-GPU testbeds, \ours reduces P90 TTFT by up to 92.6\% relative to baselines at their best per-workload parameter settings and serves $1.23\times$ higher load or meets a $2.9\times$ tighter SLO.
Its gains are largest in queueing time and tail TTFT at high load.
In production, replacing the previous router with \ours reduces P50, P90, and P99 TTFT by 28\%, 49\%, and 42\%, respectively.



\bibliographystyle{plain}
\bibliography{main}

\clearpage
\setcounter{page}{1}
\appendix
\section{Throughput Optimality of \ours}
\label{app:proof}

This appendix analyzes \ours in a model with fixed workloads, in which the router knows the backlogs and uncached tokens exactly.
In this model, \ours keeps the time-averaged expected backlog bounded for every load in the interior of the capacity region.
Outside the capacity region, the total backlog grows linearly under every routing policy.
The proof uses a standard Lyapunov drift argument~\cite{stolyar2005optimal, stolyar2004maxweight}.

\subsection{Model}

Time is discretized into slots $t = 0, 1, 2, \ldots$, and multiple requests may arrive in the same slot.
The system has $n$ instances.
Each instance computes at most $\mu > 0$ uncached tokens per slot and never idles while it has backlog.
Requests have types $k \in \mathcal{K}$, where $\mathcal{K}$ is finite, and a request of type $k$ routed to instance $p$ must compute $m_{k,p} \ge 0$ uncached tokens.
We assume a fixed workload: $m_{k,p}$ is determined by the given cache state and does not change with the routing history.
A finite $\mathcal{K}$ loses no generality when token counts are integers and prompt lengths are bounded, because requests with the same vector $(m_{k,p})_p$ can be merged into one type.

The requests arriving in each slot (their number and types) are i.i.d.\ across slots, and $\lambda_k$ denotes the mean number of type-$k$ requests per slot.
Let $J(t)$ be the set of requests arriving in slot $t$, indexed by $j = 1, 2, \ldots$ in routing order.
For request $j$ of type $k(j)$, we write $m_{j,p} = m_{k(j),p}$ and $M_j = \max_p m_{j,p}$.
We assume that $S(t) = \sum_{j\in J(t)} M_j$ has a finite second moment $\sigma^2 = \mathbb{E}[S(t)^2]$.
Let $p_j$ be the instance to which request $j$ is routed, and let $B_p(t) = \sum_{j \in J(t):\, p_j = p} m_{j,p}$ be the uncached tokens routed to $p$ in slot $t$.
The backlog of $p$ then evolves as
\[
  W_p(t+1) = \big[\,W_p(t) + B_p(t) - \mu\,\big]^+ .
\]

The router routes the requests of a slot one by one.
When the router routes request $j$, the router-side backlog of $p$ is $W_p(t)$ plus the uncached tokens already routed to $p$ in this slot:
\[
  \tilde W_p^{(j)} = W_p(t) + \sum_{i<j:\, p_i = p} m_{i,p} .
\]
Under \ours, the router routes request $j$ to an instance $p_j \in \arg\min_p \mathrm{cost}_j(p)$, where the routing cost~(Equation~\eqref{eq:rule}) is
\[
  \mathrm{cost}_j(p) = 2\tilde W_p^{(j)}\, m_{j,p} + m_{j,p}^2 ,
\]
and breaks ties by any rule that does not depend on later requests.
We assume that the router knows $W_p(t)$ and $m_{k,p}$ exactly.

\paragraph{Capacity region.}
Routing fractions $x = (x_{k,p})$ satisfy $x_{k,p} \ge 0$ and $\sum_p x_{k,p} = 1$ for every type $k$, where $x_{k,p}$ is the fraction of type-$k$ requests routed to instance $p$.
The capacity region consists of the arrival rates for which some routing fractions keep the mean uncached tokens routed to every instance per slot within its service rate:
\[
  \Lambda = \Big\{\lambda :\ \exists\, x\ \text{such that}\ \sum_k \lambda_k\, x_{k,p}\, m_{k,p} \le \mu\ \ \forall p\Big\}.
\]

\subsection{Theorems}

\paragraph{Theorem A.1 (Throughput optimality).}
If there exist routing fractions $x$ and $\varepsilon > 0$ such that $\sum_k \lambda_k x_{k,p} m_{k,p} \le {(1 - \varepsilon)\mu}$ for all $p$, then under \ours, for any initial state with $\mathbb{E}[\sum_p W_p(0)^2] < \infty$,
\[
  \limsup_{T\to\infty} \frac1T\sum_{t=0}^{T-1}\mathbb E\Big[\sum_p
  W_p(t)\Big] \;\le\; \frac{\sigma^2 + n\mu^2}{2\varepsilon\mu}.
\]
This condition holds whenever $\lambda$ is in the interior of $\Lambda$: then $(1+\delta)\lambda \in \Lambda$ for some $\delta > 0$, and the corresponding routing fractions satisfy the condition with $\varepsilon = \delta/(1+\delta)$.
Because the routing cost of \ours depends neither on $\lambda$ nor on $x$, the bound holds for every load in the interior of $\Lambda$ although \ours does not know $\lambda$.

\paragraph{Proof.}
We use the Lyapunov function $V(t) = \sum_p W_p(t)^2$, which equals $2\Phi$ for the backlog potential $\Phi$ in Equation~\eqref{eq:potential}.
Within slot $t$, we write $W_p = W_p(t)$ and $B_p = B_p(t)$.

We first bound the change of $V$ over one slot.
For any real $y$, $([y]^+)^2 \le y^2$.
Taking $y = W_p + B_p - \mu$ and using $B_p \ge 0$ gives
\[
  \begin{aligned}
    W_p(t+1)^2 &\le (W_p+B_p)^2 - 2\mu(W_p+B_p) + \mu^2 \\
               &\le (W_p+B_p)^2 - 2\mu W_p + \mu^2 ,
  \end{aligned}
\]
and summing over $p$ yields
\begin{equation*}
  \begin{aligned}
    V(t+1)-V(t) &\le \sum_p\big[(W_p+B_p)^2 - W_p^2\big] \\
                &\quad - 2\mu\sum_p W_p + n\mu^2 .
  \end{aligned} \tag{A.1}
\end{equation*}

We next show that the first term of (A.1) equals the total routing cost $\sum_j \mathrm{cost}_j(p_j)$ that \ours incurs in slot $t$.
Consider the requests routed to $p$ in this slot in routing order.
The first of them sees the router-side backlog $W_p$, and the last of them leaves it at $W_p + B_p$.
Each request $j$ raises this backlog from $\tilde W_p^{(j)}$ to $\tilde W_p^{(j)} + m_{j,p}$, which is the backlog that the next request routed to $p$ sees.
The differences of squares therefore telescope:
\[
  \begin{aligned}
    (W_p+B_p)^2 - W_p^2
    &= \sum_{j:\,p_j=p}\Big[\big(\tilde W_p^{(j)} + m_{j,p}\big)^2
       - \big(\tilde W_p^{(j)}\big)^2\Big] \\
    &= \sum_{j:\,p_j=p}\mathrm{cost}_j(p).
  \end{aligned}
\]
Summing this identity over $p$ proves the claim.

We then compare this total with randomized routing according to the routing fractions $x$ in the hypothesis.
For each request $j$, draw $q_j$ independently of all other randomness, with $q_j = p$ with probability $x_{k(j),p}$.
This randomized routing appears only in the analysis.
Because $p_j$ minimizes $\mathrm{cost}_j(\cdot)$, $\mathrm{cost}_j(p_j) \le \mathrm{cost}_j(q_j)$.
Requests routed earlier in this slot raise $\tilde W_{q_j}^{(j)}$ above $W_{q_j}(t)$ by at most $S_{<j} = \sum_{i<j} M_i$, and $m_{j,q_j} \le M_j$, so
\[
  \mathrm{cost}_j(q_j) \le 2W_{q_j}(t)\,m_{j,q_j} + 2S_{<j}M_j + M_j^2 .
\]
Summing over $j$, the last two terms add up to exactly $(\sum_j M_j)^2 = S(t)^2$, which gives
\begin{equation*}
  \sum_j \mathrm{cost}_j(p_j) \;\le\; \sum_j 2W_{q_j}(t)\,m_{j,q_j}
  \;+\; S(t)^2. \tag{A.2}
\end{equation*}

It remains to take conditional expectations given $W(t)$.
The backlog $W(t)$ depends only on the initial state, the arrivals in slots before $t$, and tie-breaking decisions that do not depend on later requests.
The arrivals in slot $t$ and the draws of $q_j$ are therefore independent of $W(t)$, so $\mathbb E[S(t)^2 \mid W(t)] = \sigma^2$ and
\[
  \begin{aligned}
    \mathbb E\Big[\sum_j 2W_{q_j}(t)\,m_{j,q_j}\ \Big|\ W(t)\Big]
    &= 2\sum_p W_p(t)\sum_k \lambda_k\, x_{k,p}\, m_{k,p} \\
    &\le 2(1-\varepsilon)\mu\sum_p W_p(t).
  \end{aligned}
\]
Substituting (A.2) into (A.1), taking conditional expectations given $W(t)$, and applying these two relations gives the drift condition
\begin{equation*}
  \begin{aligned}
    \mathbb E\big[V(t+1)-V(t)\,\big|\,W(t)\big]
    &\le -2\varepsilon\mu\sum_p W_p(t) \\
    &\quad + \sigma^2 + n\mu^2 .
  \end{aligned} \tag{A.3}
\end{equation*}

Finally, dropping the negative term in (A.3) and taking expectations gives $\mathbb E[V(t+1)] \le \mathbb E[V(t)] + \sigma^2 + n\mu^2$, so $\mathbb E[V(t)] < \infty$ for every $t$ by induction from $\mathbb E[V(0)] < \infty$.
Taking expectations in (A.3), summing over $t = 0, \ldots, T-1$, and using $V(T) \ge 0$, we obtain
\[
  2\varepsilon\mu\sum_{t<T}\mathbb E\Big[\sum_p W_p(t)\Big] \;\le\;
  T(\sigma^2+n\mu^2) + \mathbb E[V(0)].
\]
Dividing both sides by $2\varepsilon\mu T$ and letting $T \to \infty$ gives the theorem. $\blacksquare$

\paragraph{Proposition A.2 (Instability outside the capacity region).}
If $\lambda \notin \Lambda$, then under any routing policy the total backlog grows linearly, both in expectation and almost surely.

\paragraph{Proof.}
We first show that $\lambda \notin \Lambda$ if and only if there exist $a_p \ge 0$ with $\sum_p a_p = 1$ such that
\[
  \sum_k \lambda_k \min_p\, a_p\, m_{k,p} \;>\; \mu .
\]
Let $x$ range over routing fractions and $a$ over probability vectors on the $n$ instances.
Then
\[
  \begin{aligned}
    \min_x \max_p \sum_k \lambda_k x_{k,p} m_{k,p}
    &= \min_x \max_a \sum_k \lambda_k \sum_p a_p x_{k,p} m_{k,p} \\
    &= \max_a \sum_k \lambda_k \min_p a_p m_{k,p} .
  \end{aligned}
\]
The first equality holds because a linear function of $a$ attains its maximum over probability vectors at a vertex.
The second equality follows from the minimax theorem (equivalently, linear programming duality), which applies because the objective is bilinear in $(x, a)$ and, since $\mathcal{K}$ is finite, both ranges are compact convex polytopes.
For fixed $a$, the inner minimum routes each type $k$ to an instance that minimizes $a_p m_{k,p}$.
Because $\lambda \in \Lambda$ if and only if the left-hand side is at most $\mu$, the claim follows.

Fix such a vector $a$, and consider the weighted backlog $U(t) = \sum_p a_p W_p(t)$ under any routing policy.
Because $[y]^+ \ge y$, $a_p \ge 0$, and $\sum_p a_p = 1$,
\[
  U(t+1) \ge U(t) + \sum_p a_p B_p(t) - \mu \ge U(t) + Z(t) - \mu ,
\]
where $Z(t) = \sum_{j\in J(t)} \min_p a_p m_{j,p}$.
The second inequality holds because each request $j$ adds $a_{p_j} m_{j,p_j} \ge \min_p a_p m_{j,p}$ to $\sum_p a_p B_p(t)$.
Because $Z(t)$ depends only on the arrivals in slot $t$, the $Z(t)$ are i.i.d.\ across slots with mean $\mu + \delta$, where $\delta = \sum_k \lambda_k \min_p a_p m_{k,p} - \mu >\nobreak 0$.
Hence $U(t) \ge U(0) + \sum_{s<t}(Z(s) - \mu)$, so $\mathbb{E}[U(t)] \ge \mathbb{E}[U(0)] + \delta t$.
By the strong law of large numbers, $\liminf_{t\to\infty} U(t)/t \ge \delta$ almost surely.
Since $\sum_p W_p(t) \ge U(t)$, the total backlog grows linearly, and the system is unstable. $\blacksquare$

Theorem~A.1 and Proposition~A.2 together justify calling $\Lambda$ the capacity region of this model.
Outside $\Lambda$, the total backlog grows linearly under every routing policy, whereas \ours keeps the time-averaged expected backlog bounded for every load in the interior of $\Lambda$.
Neither result covers loads on the boundary of $\Lambda$.

\end{document}